\documentclass[10pt,twocolumn]{article}
\usepackage[T1]{fontenc}
\usepackage[a4paper,margin=0.75in,columnsep=0.3in]{geometry}
\usepackage{newtxtext,newtxmath}
\usepackage{amsmath,graphicx,booktabs}
\usepackage[numbers,super,sort&compress]{natbib}
\usepackage{natmove}
\usepackage[font=small,labelfont=bf]{caption}
\usepackage[hidelinks]{hyperref}
\begin{document}

\twocolumn[
\begin{center}
{\LARGE\bfseries Real-Time TDDFT with the Skala Neural-Network Functional: Excitation Energies and Current-Density Correction\par}
\vspace{1.2em}
{\large Pulkit Joshi$^{*}$ and Marek Sierka$^{*}$\par}
\vspace{0.6em}
{\small\itshape Otto Schott Institute of Materials Research, Friedrich Schiller University Jena,
L\"obdergraben 32, 07743 Jena, Germany\par}
\vspace{0.4em}
{\small E-mail: pulkit.joshi@uni-jena.de; marek.sierka@uni-jena.de\par}
\end{center}
\vspace{0.5em}
\begin{quote}
\small
\noindent\textbf{Abstract.}
We report the implementation of the neural-network exchange-correlation functional Skala in
TURBOMOLE through GauXC and its use in real-time time-dependent density functional theory with the
current-corrected kinetic energy density. Although Skala contains no exact exchange and was
trained without molecular excitation energies, it gives a mean absolute error of
0.21~eV for 34 bright valence states selected from the QUEST database, compared
with 0.26~eV for CAM-B3LYP and 0.39~eV for the meta-generalized gradient
approximations TPSS and r$^2$SCAN, and for the 26 $\pi\to\pi^*$ states among them it has
the smallest mean absolute error of the nine functionals tested. It is less accurate than PBE0 and CAM-B3LYP for the compounds of the QUEST
charge-transfer set, where its error increases with the charge-transfer character assigned in QUEST, and for Rydberg
states in the def2-TZVPD basis set; over all 49 valence states its mean absolute error of 0.24~eV
is close to the 0.23~eV of CAM-B3LYP. The current correction lowers all 50 valence
excitation energies examined, by 0.022~eV on average for $\pi\to\pi^*$ states and by up to 0.306~eV for $n\to\pi^*$
and $\sigma\to\pi^*$ states of small molecules, in agreement with a first-order estimate, and
changes the mean absolute errors by 0.02~eV or less.
\end{quote}
\vspace{1.5em}
]

\section{Introduction}
\label{sec:intro}

Time-dependent density functional theory (TDDFT) is the standard method for
computing excitation energies, which are used to predict the electronic absorption spectra of molecules~\cite{runge1984,casida1995,bauernschmitt1996}. Its accuracy
depends strongly on the exchange-correlation (XC) functional and on the character of the
excitation~\cite{jacquemin2009,laurent2013,liang2022}. Functionals without long-range exact
exchange underestimate long-range charge-transfer excitations~\cite{dreuw2003,dreuw2004,peach2008},
and the incorrect asymptotic decay of semilocal XC potentials leads to low ionization thresholds
and to errors in Rydberg energies~\cite{tozer1998,li2015}. Hybrid and range-separated hybrid
functionals reduce these errors~\cite{laurent2013,liang2022}. With the theoretical best estimates
of the QUEST database, which come from high-order coupled-cluster and selected configuration
interaction calculations, the errors of a functional can be assessed separately for each class of
excitation~\cite{veril2021,loos2025}.

Machine-learned XC functionals have reached high accuracy for ground-state
thermochemistry~\cite{kirkpatrick2021,luise2025}. It is not established whether this accuracy carries over to excited
states, because excitation energies depend on the XC potential and on its response to a change of
the density, and training on energies constrains both only indirectly~\cite{zhang2026a}. Learned functionals have so far been assessed mainly for
ground-state properties~\cite{zhang2026a}. Excited states have been addressed with DM21, for which
self-consistent energies of excited one-electron ions were
computed~\cite{kirkpatrick2021,schwalbe2022}, with a functional trained jointly on ground-state
and linear-response data~\cite{zhang2026a}, and with semilocal networks distilled from B3LYP, for
which fitting second energy derivatives improves the agreement with the B3LYP excitation
energies~\cite{eberhard2026}.

Skala~\cite{luise2025} is a recent learned functional that evaluates
a neural network on the ingredients of a meta-generalized gradient approximation (meta-GGA),
includes nonlocal layers, and contains no exact exchange. It was trained on energies and energy
differences of atoms and molecules, and molecular excitation energies were not part of the
training. For Skala, excitation energies have recently been reported only from $\Delta$SCF calculations~\cite{trushin2026}. To our knowledge, TDDFT excitation energies have not been reported.
Skala is distributed as a network that returns the XC energy and, by
backpropagation, the XC potential. Linear-response (LR) TDDFT needs in addition the second
functional derivative, which is not implemented in closed form for Skala and has to be generated
by automatic or numerical differentiation of the network. Real-time (RT)
TDDFT~\cite{yabana1996,muller2020} requires only the potential and can therefore be applied to
Skala directly.

TDDFT with a meta-GGA also requires attention to the kinetic energy density $\tau$, which is not
invariant under a gauge transformation of the orbitals. Subtracting a term in the current
density~\cite{dobson1993,becke2002} gives the current-corrected form $\tilde\tau$, which is gauge
invariant~\cite{tao2005a,bates2012}. The two forms are identical in a ground state without
current, so that a functional trained on ground-state energies is unaffected by the replacement,
but they lead to different response kernels and different excitation
energies~\cite{bates2012,bates2022}. The size and the sign of the difference depend on the
functional. For selected $n\to\pi^*$ states, the current correction was reported to change the
excitation energies on average by $-0.12$~eV with SCAN0 and by $+0.17$~eV with
M06-2X~\cite{grotjahn2022}. Current-corrected meta-GGAs have also been used in
RT-TDDFT~\cite{sato2015,wibowo2021,ofstad2023,richter2023}. For a conventional meta-GGA the shift
follows from the analytic dependence of the functional on $\tau$. For Skala this dependence is
learned from ground-state data, in which the current plays no role, and the size and sign of its current shifts are not known.

Here we report the implementation of Skala in
TURBOMOLE~\cite{balasubramani2020,franzke2023,franzke2026} through the GauXC
library~\cite{williamsyoung2020,williamsyoung2021,williamsyoung2023}, as in earlier ground-state
implementations~\cite{luise2025,poschel2026}, and its extension to RT-TDDFT with the
current-corrected kinetic energy density. The propagation and the current term are validated against LR
calculations with conventional functionals, and the RT excitation energies of Skala without the
current correction against an independent LR calculation. We compare Skala with eight conventional
functionals, from a generalized gradient approximation to range-separated hybrids, using a selected
subset of the QUEST reference values for valence and Rydberg states. The valence states include
excitations of the compounds of the QUEST set for intramolecular charge transfer. We also determine
how the current correction changes the excitation energies and their accuracy.

\section{Theory and Implementation}
\label{sec:theory}

\subsection{Current-corrected kinetic energy density}
\label{sec:theory-tau}

For occupied Kohn--Sham (KS) orbitals $\varphi_{i\sigma}$ the kinetic energy density, the paramagnetic
current density and the current-corrected kinetic energy density are, in atomic units,
\begin{equation}
\begin{gathered}
  \tau_\sigma = \frac{1}{2}\sum_i |\nabla\varphi_{i\sigma}|^2, \\[4pt]
  \mathbf{j}_\sigma = \operatorname{Im}\sum_i \varphi_{i\sigma}^*\nabla\varphi_{i\sigma}, \\[4pt]
  \tilde\tau_\sigma = \tau_\sigma - \frac{|\mathbf{j}_\sigma|^2}{2\rho_\sigma},
\end{gathered}
  \label{eq:defs}
\end{equation}
with the spin density $\rho_\sigma$. A position-dependent phase applied to all orbitals changes
$\tau_\sigma$ and $\mathbf{j}_\sigma$ but not $\tilde\tau_\sigma$~\cite{tao2005a,bates2012}. For
a closed-shell ground state the orbitals can be chosen real, $\mathbf{j}_\sigma$ vanishes, and
both forms give the same energy and orbitals. They differ once a perturbation induces a current.
We denote the two forms of a functional by ($\tau$) and ($\tilde\tau$), as in Skala($\tau$) and
Skala($\tilde\tau$), and define the current shift of an excitation energy $\omega$ as
$\Delta_j = \omega(\tilde\tau) - \omega(\tau)$.

Since $\mathbf{j}_\sigma$ vanishes in the ground state, the leading change of the XC energy is
quadratic in the current,
\begin{equation}
\begin{gathered}
  E_\mathrm{xc}[\tilde\tau] = E_\mathrm{xc}[\tau]
  - \sum_\sigma \int v_{\tau\sigma}(\mathbf{r})\,
  \frac{|\mathbf{j}_\sigma(\mathbf{r})|^2}{2\rho_\sigma(\mathbf{r})}\,\mathrm{d}\mathbf{r}
  + \mathcal{O}(j^4), \\[4pt]
  v_{\tau\sigma} = \frac{\delta E_\mathrm{xc}}{\delta\tau_\sigma}.
\end{gathered}
  \label{eq:expand}
\end{equation}
This term is the current-dependent contribution to the LR kernel~\cite{bates2012,bates2022}. For
real orbitals it shifts a closed-shell singlet excitation $n$ to first order by
\begin{equation}
\begin{gathered}
  \Delta_j^{(1)} = -\int v_\tau(\mathbf{r})\,\frac{|\mathbf{J}_n(\mathbf{r})|^2}{\rho(\mathbf{r})}\,
  \mathrm{d}\mathbf{r}, \\[4pt]
  \mathbf{J}_n = \sum_{ia} (X - Y)_{ia}\,\bigl(\varphi_i\nabla\varphi_a - \varphi_a\nabla\varphi_i\bigr),
\end{gathered}
  \label{eq:firstorder}
\end{equation}
where $\mathbf{J}_n$ is the transition current density, $i$ and $a$ label occupied and virtual
orbitals, $X$ and $Y$ are the LR amplitudes of one spin, normalized to
$\sum_{ia}(X^2-Y^2)_{ia} = 1/2$, and $\rho$ and $v_\tau$ are the total density and the
derivative $\delta E_\mathrm{xc}/\delta\tau$ of the spin-unpolarized ground state (Section~S1 of the Supporting Information).
For Skala, $v_\tau$ is the derivative of the total network energy, including its nonlocal
layers. The shift is thus determined by the $\tau$ derivative of the functional in the region
where the transition current flows. We evaluated Eq.~\eqref{eq:firstorder} with $v_\tau$, the density and the LR amplitudes of
Skala($\tau$), taken from the LR calculations described in Section~\ref{sec:methods}.

\subsection{Real-time TDDFT in TURBOMOLE}
\label{sec:theory-rt}

We use the RT-TDDFT implementation of M\"uller, Sharma and Sierka~\cite{muller2020} and summarize
its working equations. The one-particle density matrix $\mathbf{D}(t)$ and the KS matrix
$\mathbf{F}(t)$, both transformed to an orthonormal basis, obey the von Neumann equation
\begin{equation}
\begin{gathered}
  \mathrm{i}\,\frac{\partial\mathbf{D}(t)}{\partial t} = \bigl[\mathbf{F}(t),\mathbf{D}(t)\bigr], \\[4pt]
  \mathbf{F} = \mathbf{F}^0 + \mathbf{F}^E, \\[4pt]
  F^E_{\mu\nu} = -\sum_{k=x,y,z} M^k_{\mu\nu}E_k,
\end{gathered}
  \label{eq:lvn}
\end{equation}
where $\mathbf{F}^0$ is the KS matrix without the field, $\mathbf{E}(t)$ is a spatially uniform
electric field and $M^k_{\mu\nu} = -\int \chi_\mu(\mathbf{r})\,r_k\,\chi_\nu(\mathbf{r})\,\mathrm{d}\mathbf{r}$
are the dipole moment matrices in the Gaussian basis functions $\chi_\mu$ for the Cartesian
directions $k$, transformed to the same orthonormal basis. The density matrix is propagated over a time step $\Delta t$ with the unitary
Magnus propagator, which to second order reads
\begin{equation}
\begin{gathered}
  \mathbf{D}(t+\Delta t) = \mathbf{U}\,\mathbf{D}(t)\,\mathbf{U}^\dagger, \\[4pt]
  \mathbf{U} = \exp\bigl[-\mathrm{i}\,\Delta t\,\mathbf{F}(t+\Delta t/2)\bigr].
\end{gathered}
  \label{eq:magnus}
\end{equation}
The KS matrix at the midpoint of the time step is obtained with a predictor--corrector scheme,
and the Coulomb contribution to $\mathbf{F}^0$ is evaluated with density fitting and the
continuous fast multipole method~\cite{lazarski2015,muller2020}. The system is excited by a
Gaussian field pulse of amplitude $A$, center $t_0$ and width $t_\mathrm{w}$,
$E_k(t) = A\exp[-(t-t_0)^2/(2t_\mathrm{w}^2)]$. The induced dipole moment
$\mu^\mathrm{ind}_l(t) = \operatorname{Tr}[\mathbf{M}^l\mathbf{D}(t)] - \mu^0_l$, where
$\mu^0_l$ is the dipole moment of the ground state, gives the polarizability and the absorption
cross section~\cite{muller2020},
\begin{equation}
\begin{gathered}
  \alpha_{kl}(\omega) = \frac{\int \mathrm{e}^{\mathrm{i}\omega t}\,\mu^\mathrm{ind}_l(t)\,
  \mathrm{e}^{-\gamma t}\,\mathrm{d}t}{\int \mathrm{e}^{\mathrm{i}\omega t}\,E_k(t)\,\mathrm{d}t}, \\[4pt]
  S(\omega) = \frac{4\pi\omega}{3c}\sum_{k}\operatorname{Im}\alpha_{kk}(\omega),
\end{gathered}
  \label{eq:strength}
\end{equation}
with the damping constant $\gamma$ and the speed of light $c$. The peaks of $S(\omega)$ lie at the
excitation energies and have a full width at half maximum of $2\gamma$. Spectra are reported as
the oscillator-strength density $(c/2\pi^2)\,S(\omega)$, whose integral over a peak is the
oscillator strength. The XC functional enters only through its contribution to $\mathbf{F}^0$.

\subsection{Skala in TURBOMOLE}
\label{sec:theory-skala}

In Skala the XC energy is the integral of the local-density exchange energy density multiplied by an
enhancement factor that a neural network computes from the spin-resolved meta-GGA
ingredients~\cite{luise2025}. Nonlocal layers of the network couple the grid points of each atom
through a coarse point at the nucleus. We use the released skala-1.1 model~\cite{skalamodel}. GauXC
evaluates the model on the molecular integration grid and obtains the XC potential by
backpropagation~\cite{skalacode}. We interfaced GauXC with the ground-state and RT-TDDFT
code of TURBOMOLE. For the ground state the interface passes the density matrix to
GauXC and receives the XC energy and the XC matrix $\mathbf{V}_\mathrm{xc}$, the XC contribution to
$\mathbf{F}^0$.

\begin{figure*}[tbp]
\centering
\includegraphics[width=\textwidth]{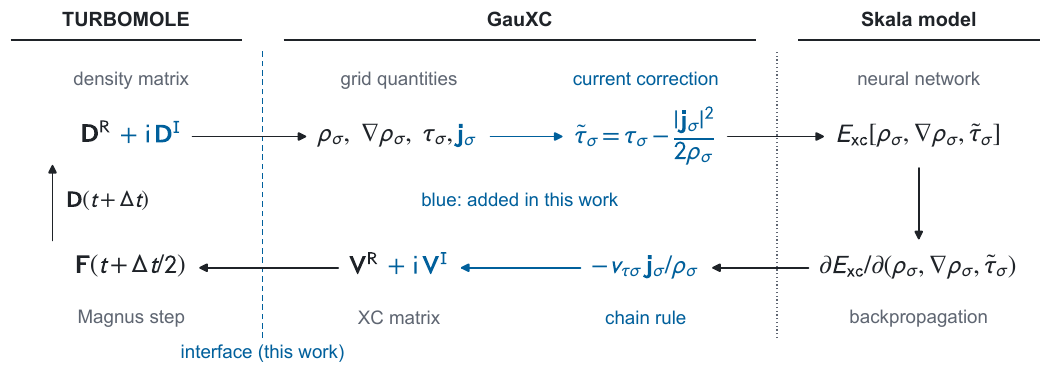}
\caption{Evaluation of Skala in one time step of the RT-TDDFT propagation. TURBOMOLE passes the
real and imaginary parts of the density matrix to GauXC, which forms the density, its gradient,
the kinetic energy density and the current density on the integration grid. The Skala model
returns the XC energy and, by backpropagation, its derivatives, from which GauXC assembles the
real and imaginary parts of the XC matrix, $\mathbf{V}^\mathrm{R}$ and $\mathbf{V}^\mathrm{I}$, for the
propagation step. Blue marks what was added in
this work: the interface between TURBOMOLE and GauXC, the imaginary part of the density matrix
and the current density in GauXC, the current correction of the kinetic energy density with its
chain-rule term, and the imaginary part of the XC matrix. GauXC, its coupling to the Skala model
and the propagation in TURBOMOLE were available before.}
\label{fig:scheme}
\end{figure*}

Figure~\ref{fig:scheme} shows how Skala is evaluated during the propagation. In RT-TDDFT the density matrix is complex. We extended the GauXC interface accordingly: from the
complex density matrix GauXC constructs $\rho_\sigma$, its gradient, $\tau_\sigma$ and
$\mathbf{j}_\sigma$, evaluates the network with $\tau_\sigma$ or $\tilde\tau_\sigma$, and
integrates the derivatives into the XC matrix
$\mathbf{V}_\mathrm{xc} = \mathbf{V}^\mathrm{R} + \mathrm{i}\mathbf{V}^\mathrm{I}$, whose imaginary part contains the current
response of Eq.~\eqref{eq:expand}. The functional is used in the adiabatic approximation, that
is, it is evaluated with the instantaneous density matrix. The
network parameters are unchanged. The model can be evaluated on a graphics processing unit
while the integration runs on the central processing unit (Section~S1).

For a functional that is available only as a neural network, RT propagation has practical advantages
over LR. It needs only the XC potential, which backpropagation supplies to working precision. The
current correction enters the propagation analytically, through the network input and the
chain-rule terms of the XC matrix, and requires no separate kernel term. LR needs the action of
the XC kernel, which for Skala is obtained by finite differences at the cost of two evaluations of
the potential per trial vector (Section~\ref{sec:methods}). One propagation per field direction
gives the absorption spectrum over the whole energy range, whereas the cost of an LR calculation
grows with the number of excited states. RT propagation also extends to response beyond the
linear regime. The dipole spectrum contains the bright singlet states. Their character is
assigned with an LR calculation for Skala($\tau$), described in Section~\ref{sec:methods}.

\section{Computational Details}
\label{sec:methods}

Unless noted otherwise, the calculations used the def2-TZVPD basis set~\cite{weigend2005,rappoport2010} and the QUEST
geometries~\cite{questdbsite}, with density fitting in the corresponding auxiliary basis
sets~\cite{weigend2006}. For Skala, one propagation was made for a weak field pulse along each
Cartesian direction. The induced dipole moment was damped with $\gamma = 0.006~E_\mathrm{h}$
(hartree), which gives a full width at half maximum of 0.33~eV, and the excitation energies were
obtained by fitting the analytic line shape to the spectrum. The pulse, the propagation and the fit
are specified in Section~S2. The conventional
functionals PBE~\cite{perdew1996}, TPSS~\cite{tao2003}, r$^2$SCAN~\cite{furness2020},
M06~\cite{zhao2008}, B3LYP~\cite{becke1993,lee1988,vosko1980,stephens1994},
PBE0~\cite{adamo1999,ernzerhof1999}, CAM-B3LYP~\cite{yanai2004} and
$\omega$B97X-D~\cite{chai2008} were treated by LR-TDDFT~\cite{bauernschmitt1996}, with TPSS,
r$^2$SCAN and M06 in both forms.

Reference values are theoretical best estimates from the QUEST
database~\cite{loos2025,loos2021}, in aug-cc-pVQZ where QUEST gives them and in aug-cc-pVTZ
otherwise~\cite{dunning1989,kendall1992,woon1993}. We consider dipole-allowed singlet excitations
of closed-shell molecules with a reference oscillator strength of at least 0.01, single-excitation
character above 85\% where QUEST gives a value, and a reference value that QUEST does not rate as
unsafe. A comparison of thirteen calculations state by state requires that each reference state is
identified unambiguously in every one of them, by its symmetry and its valence or Rydberg
character, and states for which this is not possible were not included. Most of them lie where
valence and Rydberg states of one symmetry are close and change their order or mix differently
from functional to functional. For such regions a comparison of whole spectra would be more
appropriate. The two Rydberg
states of CO were not included either, because the lowest Skala Rydberg lines of these symmetries shift by about 2~eV when
further diffuse functions are added. Section~S3 gives the criteria and the number of states at
each step of the selection. The benchmark comprises 72 states in 47 molecules:
15 valence states of the compounds that QUEST compiled for intramolecular charge
transfer~\cite{loos2021}, referred to as the charge-transfer set, 34 valence states of
the other QUEST molecules, referred to as the main set, and 23 Rydberg states. The
charge-transfer set is defined by its compounds and also contains local excitations.

Computed and reference states were matched by their irreducible representation and their valence
or Rydberg character, taken from the natural transition orbitals~\cite{martin2003} of an LR
calculation. For Skala this was an LR calculation for Skala($\tau$) with the Skala
package~\cite{skalapackage} in PySCF~\cite{sun2018,sun2020}, in which the action of the XC kernel
on a trial density is obtained by a central finite difference of the XC potential, or by automatic
differentiation for ethylene (Section~S2). The RT spectra were fitted independently of these LR
calculations, and the RT peaks were then paired with the LR states of the same polarization
(Section~S3). The Skala energies used in the statistics are RT values. We report
the mean signed error (MSE), the mean absolute error (MAE), the standard deviation (SD) and the
largest absolute error (Max) of $E_\mathrm{calc}-E_\mathrm{ref}$ in eV.

\section{Results and Discussion}\label{sec:results}

\subsection{Validation}
\label{sec:validation}

\begin{figure}[tbp]
\centering
\includegraphics[width=\columnwidth]{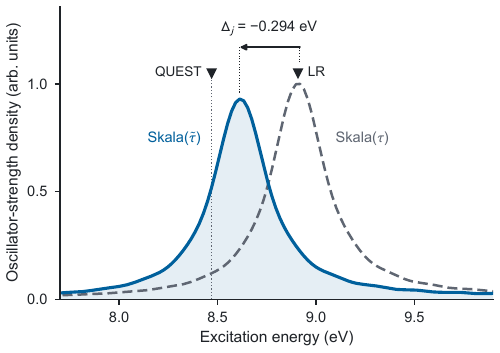}
\caption{Absorption peak of the $1\,^1\Pi$ state of CO from RT-TDDFT with Skala($\tau$) and
Skala($\tilde\tau$) in def2-TZVPD, on a common intensity scale. The triangles mark the LR
excitation energy of Skala($\tau$) obtained with PySCF and the QUEST reference value. The arrow
indicates the current shift $\Delta_j$.}
\label{fig:spectrum}
\end{figure}

We validated the implementation in three steps, from the propagation to the current term and to
Skala itself. First, RT and LR excitation energies of water, formaldehyde, ethylene and CO agree
within 0.001~eV for PBE and both forms of TPSS, within 0.002~eV for B3LYP and M06 and within
0.007~eV for CAM-B3LYP and $\omega$B97X-D, and the RT and LR current shifts of M06 for these molecules and of TPSS for water and
formaldehyde agree within 0.001~eV (Section~S2). This verifies the propagation and the extraction of the excitation
energies from the spectra. Second, to test the current term in the code path used for Skala, we
passed TPSS through the same GauXC interface for CO, CF$_2$, formaldehyde, ethylene and pyrazine.
The RT current shifts agree with the native LR values within 0.001~eV for 16 of 18 states,
including the two largest ($-0.096$~eV for CO $1\,^1\Pi$ and $-0.095$~eV for CF$_2$ $1\,^1B_1$).
The exceptions are two neighboring $^1B_{1u}$ states of pyrazine (0.003 and 0.006~eV), whose
lines overlap. For the second of them the native RT calculation of TPSS shows the same deviation
from LR as the calculation through the interface, a shift of opposite sign ($+0.005$ and
$+0.003$ against $-0.003$~eV), so that it stems from the fit of the two lines and not from the
interface (Section~S5). This verifies
$\tilde\tau$ as passed to the functional and its use in the propagation. The response of the
network is examined with the first-order estimate in Section~\ref{sec:res-shift}. Third, for Skala($\tau$) the RT excitation energies from TURBOMOLE
and the LR energies from PySCF, which use the same model in two independent implementations of
the response, differ by 0.001~eV on average and by at most 0.010~eV for the
72 states used in the statistics. Figure~\ref{fig:spectrum} shows the $1\,^1\Pi$ peak of
CO as an example. The ground-state energies of water from the two programs agree to better than
$10^{-7}~E_\mathrm{h}$. A finer integration grid changes the Skala excitation energies by at most
0.018~eV and the current shifts by at most 0.001~eV. Halving the time step changes three Skala
energies of CO by less than 0.001~eV, and for PBE neither the time step nor the damping changes
the excitation energies by 0.001~eV (Section~S2).

\subsection{Excitation energies}
\label{sec:res-accuracy}

\begin{figure*}[tbp]
\centering
\includegraphics[width=\textwidth]{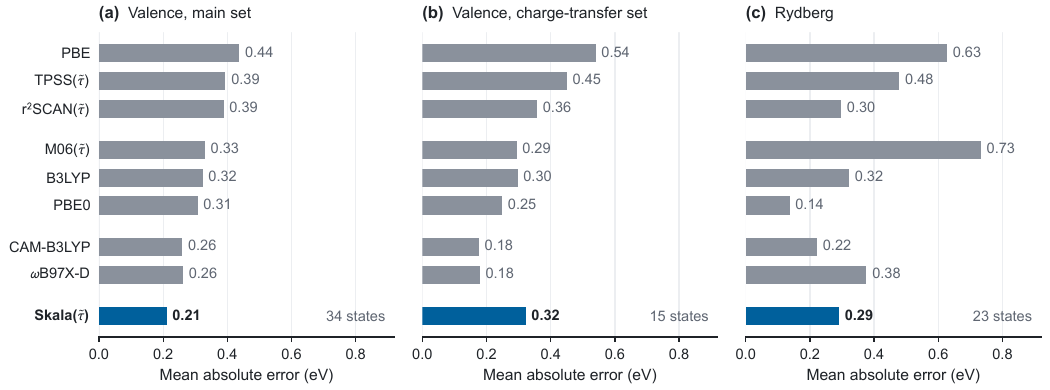}
\caption{Mean absolute errors of vertical excitation energies with respect to the QUEST reference
values (def2-TZVPD) for (a) valence states of the main set, (b) valence states of the
charge-transfer set and (c) Rydberg states. TPSS, r$^2$SCAN, M06 and Skala are shown with the
current-corrected kinetic energy density $\tilde\tau$; the values for $\tau$ are given in
Table~\ref{tab:accuracy}.}
\label{fig:accuracy}
\end{figure*}

\begin{table*}[tbp]
\caption{Error Statistics (eV) of Vertical Excitation Energies with Respect to the QUEST Reference
Values}
\label{tab:accuracy}
\centering
\footnotesize
\setlength{\tabcolsep}{4pt}
\begin{tabular}{@{}lrrrrrrrrrrrr@{}}
\toprule
 & \multicolumn{4}{c}{Main set$^a$}
 & \multicolumn{4}{c}{Charge-transfer set$^b$}
 & \multicolumn{4}{c}{Rydberg$^c$} \\
\cmidrule(lr){2-5}\cmidrule(lr){6-9}\cmidrule(l){10-13}
Functional & MSE & MAE & SD & Max & MSE & MAE & SD & Max & MSE & MAE & SD & Max \\
\midrule
PBE & $-0.25$ & 0.44 & 0.46 & 1.00 & $-0.54$ & 0.54 & 0.30 & 1.02 & $-0.58$ & 0.63 & 0.37 & 1.22 \\
\midrule
TPSS($\tilde\tau$) & $-0.16$ & 0.39 & 0.43 & 0.88 & $-0.45$ & 0.45 & 0.31 & 0.94 & $-0.42$ & 0.48 & 0.34 & 0.96 \\
TPSS($\tau$) & $-0.14$ & 0.38 & 0.43 & 0.87 & $-0.45$ & 0.45 & 0.31 & 0.93 & $-0.41$ & 0.47 & 0.34 & 0.96 \\
r$^2$SCAN($\tilde\tau$) & $-0.02$ & 0.39 & 0.45 & 0.82 & $-0.31$ & 0.36 & 0.33 & 0.79 & $+0.24$ & 0.30 & 0.36 & 1.55 \\
r$^2$SCAN($\tau$) & $+0.04$ & 0.39 & 0.45 & 0.78 & $-0.29$ & 0.35 & 0.33 & 0.78 & $+0.30$ & 0.34 & 0.36 & 1.58 \\
\midrule
M06($\tilde\tau$) & $-0.11$ & 0.33 & 0.37 & 0.76 & $-0.24$ & 0.29 & 0.27 & 0.65 & $-0.71$ & 0.73 & 0.30 & 1.21 \\
M06($\tau$) & $-0.14$ & 0.35 & 0.37 & 0.78 & $-0.26$ & 0.30 & 0.27 & 0.66 & $-0.80$ & 0.82 & 0.30 & 1.23 \\
B3LYP & $-0.07$ & 0.32 & 0.37 & 0.76 & $-0.25$ & 0.30 & 0.28 & 0.68 & $-0.26$ & 0.32 & 0.25 & 0.74 \\
PBE0 & $+0.01$ & 0.31 & 0.36 & 0.68 & $-0.14$ & 0.25 & 0.26 & 0.52 & $+0.03$ & 0.14 & 0.25 & 1.05 \\
\midrule
CAM-B3LYP & $+0.06$ & 0.26 & 0.31 & 0.52 & $+0.02$ & 0.18 & 0.22 & 0.34 & $+0.15$ & 0.22 & 0.30 & 1.23 \\
$\omega$B97X-D & $+0.07$ & 0.26 & 0.31 & 0.53 & $+0.05$ & 0.18 & 0.21 & 0.31 & $+0.37$ & 0.38 & 0.34 & 1.54 \\
\midrule
Skala($\tilde\tau$) & $-0.03$ & 0.21 & 0.26 & 0.62 & $-0.32$ & 0.32 & 0.28 & 0.82 & $+0.24$ & 0.29 & 0.30 & 1.12 \\
Skala($\tau$) & $+0.03$ & 0.23 & 0.28 & 0.58 & $-0.31$ & 0.31 & 0.29 & 0.81 & $+0.26$ & 0.29 & 0.29 & 1.11 \\
\bottomrule
\end{tabular}

\smallskip
\begin{minipage}{0.97\linewidth}
\footnotesize
\raggedright
Mean signed error (MSE), mean absolute error (MAE), standard deviation (SD) and largest absolute
error (Max) of $E_\mathrm{calc}-E_\mathrm{ref}$ in the def2-TZVPD basis set. Skala from RT-TDDFT, all other
functionals from LR-TDDFT. $^a$34 valence states of the main set.
$^b$15 valence states of the charge-transfer set~\cite{loos2021}. $^c$23 Rydberg states.
The Skala excitation energies of all states are given in Section~S4.\par
\end{minipage}
\end{table*}

For the 34 valence states of the main set, Skala($\tilde\tau$) has the smallest MAE of
all functionals, 0.21~eV (Figure~\ref{fig:accuracy}a, Table~\ref{tab:accuracy}).
The range-separated hybrids CAM-B3LYP and $\omega$B97X-D follow with 0.26~eV and
PBE0 with 0.31~eV. The meta-GGAs TPSS and r$^2$SCAN, which are built from the same
local ingredients as Skala, have MAEs of 0.39~eV. The SD of Skala,
0.26~eV, is also the smallest, whereas its largest error
(0.62~eV) exceeds those of the range-separated hybrids
(0.52 and 0.53~eV).

The smaller MAE of Skala for the main set comes from the $\pi\to\pi^*$ states. For these 26 states the MAE of
Skala is 0.22~eV, compared with 0.31~eV or more for every conventional functional. For the 8 $n\to\pi^*$ and $\sigma\to\pi^*$ states it is
0.19~eV, comparable to B3LYP (0.17~eV) and M06 (0.19~eV) and above PBE0
(0.13~eV) and the range-separated hybrids (0.09 and
0.08~eV). The remaining errors of Skala are systematic for two series of conjugated molecules. The underestimation of the polyene excitation energies grows with chain length ($-0.33$,
$-0.51$ and $-0.62$~eV for butadiene, hexatriene and octatetraene), and the streptocyanine
excitation energies are overestimated
($+0.27$, $+0.32$ and $+0.38$~eV for streptocyanine-C1, -C3 and -C5). Both trends occur with all
functionals of this study. For the streptocyanines the errors of Skala are the smallest of all
meta-GGA and hybrid functionals, and for the polyenes they are close to those of the
range-separated hybrids. The opposite signs of these errors contribute to the small MSE of Skala,
$-0.03$~eV.

For the charge-transfer set the order of the functionals changes
(Figure~\ref{fig:accuracy}b). Skala underestimates all 15 excitation energies, with an
MSE of $-0.32$~eV, and its MAE of 0.32~eV is above that of
CAM-B3LYP and $\omega$B97X-D (both 0.18~eV). The errors follow the
charge-transfer labels of QUEST~\cite{loos2025}. For the 8 states without a label
the MAE of Skala is 0.13~eV, below that of CAM-B3LYP
(0.24~eV). It rises to 0.44~eV for the
3 states labeled as weak and to 0.62~eV for the
4 states labeled as strong charge transfer, with the largest errors, $-0.71$ to
$-0.82$~eV, for nitrobenzene, nitroaniline and nitrodimethylaniline. PBE and TPSS underestimate
all 15 energies as well. An underestimation that increases with the charge-transfer character is
expected for functionals without long-range exact exchange~\cite{dreuw2003,dreuw2004,peach2008}.
Across all 49 valence states, the MAE of Skala is 0.24~eV and that of CAM-B3LYP is 0.23~eV.

For Rydberg states Skala is less accurate than PBE0 and CAM-B3LYP (Figure~\ref{fig:accuracy}c).
It overestimates them by 0.24~eV on average, and its MAE of
0.29~eV is close to that of r$^2$SCAN (0.30~eV) and above those of PBE0
(0.14~eV) and CAM-B3LYP (0.22~eV). The largest error of Skala is $+1.12$~eV, for the
$2\,^1B_2$ state of cyclopentadiene. Of the 23 Skala Rydberg
excitation energies, 20 lie above the negative orbital energy of the highest
occupied orbital of Skala, the continuum threshold of the KS system~\cite{casida1998}, as do
19 of the reference energies. Above
this threshold a finite basis set represents the continuum by discretized states with which the
excitations can mix, and the computed energies depend on the diffuse functions. With Skala in
aug-cc-pVTZ, the four Rydberg states of ethylene and formaldehyde in the
benchmark lie 0.34 to 1.21~eV lower than in def2-TZVPD, and three of them then lie below the
reference values, whereas three valence states of CO, ethylene and formaldehyde change by 0.04
to 0.07~eV (Section~S2). For these molecules the Rydberg energies of Skala are thus not converged
with respect to diffuse functions in def2-TZVPD, and the overestimation found here is in part an
effect of the basis set. In def2-TZVPD, PBE0 and CAM-B3LYP have smaller MAEs than Skala for these
Rydberg states.

To estimate the effect of the basis set, we repeated the PBE and CAM-B3LYP calculations for the
valence states of the main set and of benzonitrile (36 states) in aug-cc-pVTZ~\cite{dunning1989,kendall1992,woon1993},
the basis set of the reference values of 25 states. The excitation energies change by 0.04~eV
on average, and the MAEs change by 0.01~eV. Changes above 0.10~eV occur
only for a few states that mix with nearby Rydberg states in the more diffuse basis set, the
largest being 0.38~eV (CAM-B3LYP) and 0.57~eV (PBE) for the $2\,^1A_1$ state of diazomethane
(Section~S2).

\subsection{Current correction}
\label{sec:res-shift}

\begin{figure*}[tbp]
\centering
\includegraphics[width=\textwidth]{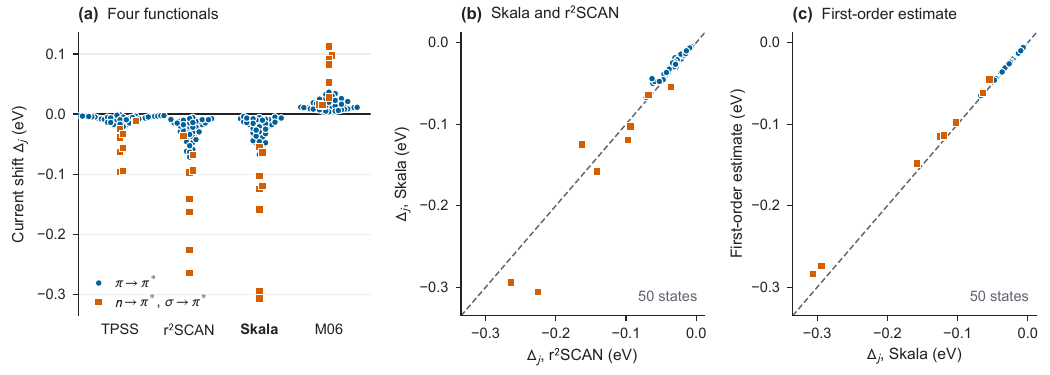}
\caption{Current shifts $\Delta_j = \omega(\tilde\tau) - \omega(\tau)$ of valence excitation
energies (def2-TZVPD). Circles: $\pi\to\pi^*$ states; squares: $n\to\pi^*$ and $\sigma\to\pi^*$
states. (a) Shifts of 50 states for r$^2$SCAN and Skala and of 49 states for
TPSS and M06; each symbol is one state. (b) Skala against r$^2$SCAN for the same 50
states. (c) First-order estimate of Eq.~\eqref{eq:firstorder} against the computed shift of Skala for
the same 50 states. The lines in (b) and (c)
mark equality.}
\label{fig:shift}
\end{figure*}

The current correction lowers the excitation energy of all 50 valence states
for which both Skala forms were computed (Figure~\ref{fig:shift}a). These are the 49
valence states of Table~\ref{tab:accuracy} and the $1\,^1B_2$ state of furan, which could not be
matched for all conventional functionals. For the 42 $\pi\to\pi^*$ states the mean
shift is $-0.022$~eV, with a range from $-0.004$ to
$-0.067$~eV. The 8 states in which the electron is excited from a
lone-pair or $\sigma$ orbital are shifted more strongly, by $-0.153$~eV on average.
The largest shifts occur in small molecules: $-0.306$~eV for the $1\,^1B_1$ state of
CF$_2$ and $-0.294$~eV for the $1\,^1\Pi$ state of CO (Figure~\ref{fig:spectrum}).
Larger shifts for $n\to\pi^*$ than for most $\pi\to\pi^*$ excitations were also found with
M06-2X and SCAN0~\cite{grotjahn2022}.

For valence states the current shifts of Skala resemble those of r$^2$SCAN (Figure~\ref{fig:shift}b), for which current corrections in RT-TDDFT have previously been studied~\cite{richter2023}. The shifts of the two
functionals are correlated state by state, with a correlation coefficient of 0.98. The
mean shifts of r$^2$SCAN are $-0.027$~eV for the $\pi\to\pi^*$ states and
$-0.136$~eV for the $n\to\pi^*$ and $\sigma\to\pi^*$ states, compared with
$-0.022$ and $-0.153$~eV for Skala. TPSS gives shifts of the same sign
that are about three times smaller ($-0.008$ and $-0.052$~eV), and M06
gives positive shifts ($+0.015$ and $+0.062$~eV); for these two
functionals the $1\,^1B_2$ state of furan is not included. The opposite signs of the shifts for r$^2$SCAN and M06 parallel those reported for SCAN0 and M06-2X~\cite{grotjahn2022}.

The first-order estimate of Eq.~\eqref{eq:firstorder} reproduces the computed shifts of Skala
(Figure~\ref{fig:shift}c). For the 50 valence states the mean absolute deviation from the computed shift is 0.002~eV
and the largest deviation is 0.022~eV (CF$_2$). The estimate contains no adjustable parameter and
recovers between 83 and 98\% of each shift (Section~S5). According to
Eq.~\eqref{eq:firstorder}, the negative shifts mean that the learned $v_\tau$ is positive on
average where the valence transition currents flow, as for r$^2$SCAN and TPSS.

The effect of the correction on the accuracy is small. It changes the MAE of Skala from
0.23 to 0.21~eV for the valence states of the main
set and from 0.31 to 0.32~eV for the charge-transfer
set. The improvement for the main set comes from the 8 $n\to\pi^*$ and
$\sigma\to\pi^*$ states, whose MAE decreases from 0.28 to
0.19~eV, and mostly from CF$_2$ and CO. Excluding CF$_2$ and CO, the MAE of the remaining
32 main-set states is 0.23~eV without the correction and 0.22~eV with it. For Rydberg states the shifts are
of either sign and at most 0.060~eV in magnitude (Section~S4). Because gauge invariance requires the
correction, we use Skala($\tilde\tau$) as the default form.

\section{Conclusions}
\label{sec:conclusions}

We have implemented the Skala functional in TURBOMOLE through GauXC and combined it with
RT-TDDFT, including the current-corrected kinetic energy density. For Skala($\tau$), RT and LR
excitation energies agree with a mean absolute deviation of 0.001~eV and a maximum
of 0.010~eV, and the current term of the interface reproduces the LR current shifts of
TPSS within 0.001~eV for 16 of 18 states.

Skala($\tilde\tau$) has an MAE of 0.21~eV for the 34 bright valence states of the main set,
compared with 0.26~eV for the range-separated
hybrids CAM-B3LYP and $\omega$B97X-D, 0.31~eV for PBE0 and 0.39~eV for the meta-GGAs
TPSS and r$^2$SCAN. For the $\pi\to\pi^*$ states it has the smallest MAE of the functionals tested, and for
$n\to\pi^*$ and $\sigma\to\pi^*$ states its MAE is comparable to those of B3LYP and M06 and above
those of PBE0 and the range-separated hybrids. For the compounds of the
charge-transfer set and for Rydberg states in def2-TZVPD, Skala is less accurate than PBE0 and CAM-B3LYP,
and its Rydberg energies are sensitive to the diffuse functions of the basis set.

The current correction lowers all 50 valence excitation energies examined, by
0.022~eV on average for $\pi\to\pi^*$ states and by up to 0.306~eV for
$n\to\pi^*$ and $\sigma\to\pi^*$ states of small molecules, and changes the MAEs of the main set and of the charge-transfer set by
0.02~eV or less. The valence shifts are similar in size to those of r$^2$SCAN and agree with the
first-order estimate.

Skala, a functional learned from ground-state energies, thus gives the bright valence excitation
energies of the main set with a smaller MAE than the range-separated hybrids tested, and its
current shifts for valence states are reproduced by a first-order expression. The next step is the extension to dark and triplet states,
which do not appear in the dipole spectrum.

\section*{Data and Software Availability}

The data of this article are available as plain-text files on Zenodo
(\url{https://doi.org/10.5281/zenodo.24678368}): the benchmark states with their reference values,
the excitation energies of all functionals, the error statistics, the current shifts with the
first-order estimates, the Kohn--Sham thresholds, the comparison of RT and LR energies of Skala,
the basis-set test, and the Skala absorption spectra, together with a script that
recomputes the statistics and redraws Figures~\ref{fig:spectrum} to~\ref{fig:shift}. The
reference energies and safety ratings are those of the Supporting Information of the 2025 QUEST
article~\cite{loos2025}. The reference oscillator strengths are from the same release for 65
states and from ref~\citenum{loos2021} for the seven states listed in Section~S3. The
ground-state geometries are those of the QUEST database~\cite{questdbsite}, used without change.

The calculations used a development version of TURBOMOLE 8.1~\cite{balasubramani2020,franzke2023,franzke2026}.
The Skala interface and the modifications of GauXC are available to TURBOMOLE developers now and
will be part of an upcoming TURBOMOLE release. Skala was evaluated with the skala-1.1
model~\cite{luise2025,skalamodel} through GauXC 1.0.0~\cite{williamsyoung2020,williamsyoung2021,williamsyoung2023}
with the Skala extension of the Skala v1.1.1 release~\cite{skalacode}, ExchCXX 1.0.0, gau2grid
2.0.6 and LibTorch 2.6.0~\cite{paszke2019}; the five modifications of GauXC are described in
Section~S1 of the Supporting Information. The fit of the peaks used SciPy
1.16.3~\cite{virtanen2020}, and the linear-response calculations for Skala used
PySCF 2.13~\cite{sun2018,sun2020} with the skala package 2026.2~\cite{skalapackage}.

\section*{Author Information}

\subsection*{Corresponding Authors}

Pulkit Joshi, Otto Schott Institute of Materials Research, Friedrich Schiller University Jena,
L\"obdergraben 32, 07743 Jena, Germany;
E-mail: pulkit.joshi@uni-jena.de

Marek Sierka, Otto Schott Institute of Materials Research, Friedrich Schiller University Jena,
L\"obdergraben 32, 07743 Jena, Germany;
E-mail: marek.sierka@uni-jena.de

\subsection*{Notes}
The authors declare the following competing financial interest: M.S. has an equity interest in
TURBOMOLE GmbH and serves as its chief executive officer. P.J. declares no competing interests.

\section*{Supporting Information Available}
Implementation details and ground-state tests, numerical settings and convergence tests,
assignment of states, and excitation energies and
current shifts of all states (PDF).

\section*{Acknowledgement}
The authors thank the University Computing Centre of the Friedrich Schiller University Jena for
computing time on its clusters. The authors gratefully acknowledge financial support
from Deutsche Forschungsgemeinschaft (DFG, German Research Foundation) within the Collaborative
Research Centre NOA (Nonlinear Optics down to Atomic scales, CRC 1375, project no. 398816777,
project A4), the Carl Zeiss Foundation within the Breakthrough Program, and TURBOMOLE GmbH.

\bibliography{refs}

\end{document}